\documentclass[twoside,twocolumn,9pt]{article}
\usepackage{extsizes}
\usepackage[super,sort&compress,comma]{natbib} 
\usepackage[version=3]{mhchem}
\usepackage[left=1.5cm, right=1.5cm, top=1.785cm, bottom=2.0cm]{geometry}
\usepackage{balance}
\usepackage{mathptmx}
\usepackage{sectsty}
\usepackage{graphicx} 
\usepackage{lastpage}
\usepackage[format=plain,justification=justified,singlelinecheck=false,font={stretch=1.125,small,sf},labelfont=bf,labelsep=space]{caption}
\usepackage{float}
\usepackage{fancyhdr}
\usepackage{fnpos}
\usepackage[english]{babel}
\addto{\captionsenglish}{%
  
}
\usepackage{array}
\usepackage{droidsans}
\usepackage{charter}
\usepackage[T1]{fontenc}
\usepackage[usenames,dvipsnames]{xcolor}
\usepackage{setspace}
\usepackage[compact]{titlesec}
\usepackage{hyperref}

\usepackage{epstopdf}

\definecolor{cream}{RGB}{222,217,201}

\begin{document}

\pagestyle{fancy}
\thispagestyle{plain}
\fancypagestyle{plain}{
\renewcommand{\headrulewidth}{0pt}
}

\makeFNbottom
\makeatletter
\renewcommand\LARGE{\@setfontsize\LARGE{15pt}{17}}
\renewcommand\Large{\@setfontsize\Large{12pt}{14}}
\renewcommand\large{\@setfontsize\large{10pt}{12}}
\renewcommand\footnotesize{\@setfontsize\footnotesize{7pt}{10}}
\makeatother

\renewcommand{\thefootnote}{\fnsymbol{footnote}}
\renewcommand\footnoterule{\vspace*{1pt}%
\color{cream}\hrule width 3.5in height 0.4pt \color{black}\vspace*{5pt}} 
\setcounter{secnumdepth}{5}

\makeatletter 
\renewcommand\@biblabel[1]{#1}            
\renewcommand\@makefntext[1]%
{\noindent\makebox[0pt][r]{\@thefnmark\,}#1}
\makeatother 
\renewcommand{\figurename}{\small{Fig.}~}
\sectionfont{\sffamily\Large}
\subsectionfont{\normalsize}
\subsubsectionfont{\bf}
\setstretch{1.125} 
\setlength{\skip\footins}{0.8cm}
\setlength{\footnotesep}{0.25cm}
\setlength{\jot}{10pt}
\titlespacing*{\section}{0pt}{4pt}{4pt}
\titlespacing*{\subsection}{0pt}{15pt}{1pt}

\fancyfoot{}
\fancyfoot[LO,RE]{\vspace{-7.1pt}\includegraphics[height=9pt]{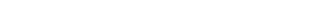}}
\fancyfoot[CO]{\vspace{-7.1pt}\hspace{11.9cm}\includegraphics{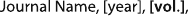}}
\fancyfoot[CE]{\vspace{-7.2pt}\hspace{-13.2cm}\includegraphics{head_foot/RF}}
\fancyfoot[RO]{\footnotesize{\sffamily{1--\pageref{LastPage} ~\textbar  \hspace{2pt}\thepage}}}
\fancyfoot[LE]{\footnotesize{\sffamily{\thepage~\textbar\hspace{4.65cm} 1--\pageref{LastPage}}}}
\fancyhead{}
\renewcommand{\headrulewidth}{0pt} 
\renewcommand{\footrulewidth}{0pt}
\setlength{\arrayrulewidth}{1pt}
\setlength{\columnsep}{6.5mm}
\setlength\bibsep{1pt}

\makeatletter 
\newlength{\figrulesep} 
\setlength{\figrulesep}{0.5\textfloatsep} 

\newcommand{\topfigrule}{\vspace*{-1pt}%
\noindent{\color{cream}\rule[-\figrulesep]{\columnwidth}{1.5pt}} }

\newcommand{\botfigrule}{\vspace*{-2pt}%
\noindent{\color{cream}\rule[\figrulesep]{\columnwidth}{1.5pt}} }

\newcommand{\dblfigrule}{\vspace*{-1pt}%
\noindent{\color{cream}\rule[-\figrulesep]{\textwidth}{1.5pt}} }

\makeatother

\twocolumn[
  \begin{@twocolumnfalse}
{\includegraphics[height=30pt]{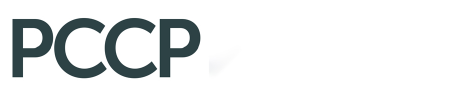}\hfill\raisebox{0pt}[0pt][0pt]{\includegraphics[height=55pt]{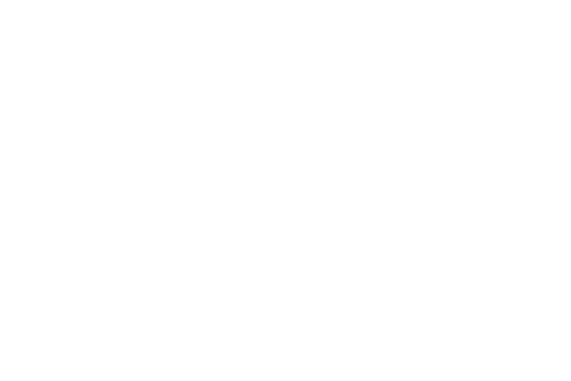}}\\[1ex]
\includegraphics[width=18.5cm]{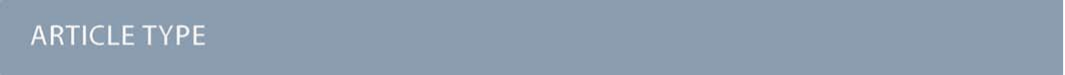}}\par
\vspace{1em}
\sffamily
\begin{tabular}{m{4.5cm} p{13.5cm} }

  \includegraphics{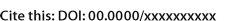} & \noindent\LARGE{\textbf{Identifying anchoring groups that are stable on the \ce{WO3} surface in aqueous environments$^\dag$
    }
  } \\
\vspace{0.3cm} & \vspace{0.3cm} \\

 & \noindent\large{Matthias Knodt$^a$ and Stephan Kümmel$^{a\ast}$} \\

\includegraphics{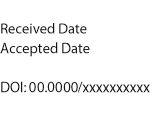} & \noindent\normalsize{Anchoring molecular complexes to a \ce{WO3} surface is a promising strategy for developing improved photoelectrochemical or photocatalytic water splitting systems. However, it is decisive that the anchoring is stable in aqueous environments. Using density functional theory we determine the binding strength of the possible anchoring groups benzoic acid, benzenesulfonic acid, benzohydroxamic acid, phenylphosphonic acid, and phenylsilanetriol on an explicitly hydrated \ce{WO3} surface with and without implicit solvation. 
The calculations show phenylphosphonic acid and phenylsilanetriol to be promising candidates for providing stable anchoring on the hydrated \ce{WO3} surface.}

\end{tabular}

 \end{@twocolumnfalse} \vspace{0.6cm}

  ]

\renewcommand*\rmdefault{bch}\normalfont\upshape
\rmfamily
\section*{}
\vspace{-1cm}


\footnotetext{\textit{$^{a}$University of Bayreuth, Theoretical Physics IV, Germany}}





\section{Introduction}\label{section_introduction}

Functionalization of surfaces with molecules is a common strategy to create desired surface properties.
Dye molecules, for example, can enhance light absorption in dye-sensitized solar cells\cite{holliman2018_a,martsinovich2011_theoretical,zhang2015_anchoring}, 
while complexes with a metal center can improve the kinetics of the oxygen evolution reaction at the photoanode in photoelectrochemical
cells\cite{arzaee2026_co,collomb2020_hybrid,kumar2022_recent,ma2018_the,materna2017_anchoring,yu2015_recent}.
In both cases, suitable anchor groups are required that provide strong binding to the surface under operational conditions, and an electronic coupling\cite{zhang2026_electrochemical} that allows for the efficient transfer of charge between the anchored molecule and the solid after an excitation by light.

Anchoring on the \ce{TiO2} surface has intensely been studied, both theoretically and experimentally, for various anchoring groups and taking into account an aqueous environment.
The primary candidates are phosphonic acid\cite{albrechts2025_adsorption,bae2004_effects,brennan2013_comparison,brewster2013_hydroxamate,canepa2019_anchoring,esarey2018_phdependence,geldof2017_binding,gillaizeau2001_phosphonate,
gong2019_influence,hanson2012_photostability,lundqvist2006_dft,luschtinetz2009_adsorption,martini2013_modular,pechy1995_preparation,nilsing2005_phosphonic,valentin2012_anatase,veclani2023_analysis,
wagstaffe2016_an,wolfram2024_phenylphosphonic,zhao2008_surface},
carboxylic acid\cite{albrechts2025_adsorption,anselmi2012_adsorption,bae2004_effects,bishop2012_a,brennan2013_comparison,brewster2013_hydroxamate,chen2017_revealing,dissanayake2026_characterization,gillaizeau2001_phosphonate,
gong2019_influence,lundqvist2006_dft,hanson2012_photostability,martini2013_modular,massin2014_tetrazole,pastore2012_computational,sharma2023_the,vittadini2000_formic},
hydroxamic acid\cite{brewster2013_hydroxamate,esarey2018_phdependence,gong2019_influence,koebl2022_benzohydroxamic,martini2013_modular,mcnamara2009_hydroxamate,mcnamara2010_water},
and hydroxyl groups\cite{finkelstein2016_direct,kaniyankandy2012_does,karthik2017_a,kristoffersen2015_catechol,li2010_hydrogen,mowbray2016_optical,terranova2010_adsorption}.
Following the periodic table, the literature also reports anchoring groups based on silane\cite{albrechts2025_adsorption,brennan2013_comparison} and sulfonic acid\cite{albrechts2025_adsorption}.
Besides \ce{TiO2}, the n-type semiconductor tungsten trioxide (\ce{WO3}) is a promising material for photoanodes in photoelectrochemical cells. 
Compared to \ce{TiO2}, \ce{WO3} exhibits enhanced absorption in the visible range and better electronic transport properties.\cite{costa2022_current,zheng2019_tungsten} Its stability under acidic conditions and its favorable band positions add to its attractiveness, and its thin film properties can be tailored in the synthesis \cite{haar2026_tailoring}.
However, studies on the binding of anchor groups to \ce{WO3} are scarce. 
We found a few experimental studies on methylene blue\cite{adhikari2017_kinetics,park2017_dye}, carboxylic acid-based adsorbates\cite{abraham2024_itaconic,bishop2012_a,dao2026_enhanced,patil2021_surfactant}, methylphosphonic acid \cite{chen2026_phosphonic}, and silane-based anchoring\cite{zhao2017_molecules,zhao2018_synergistic} on \ce{WO3} nanostructures.
For \ce{WO3} films, a detailed pH-dependence study of phosphonic acid- and hydroxamic acid-based complexes\cite{esarey2018_phdependence} and a photoelectrochemical study about phosphonic acid-based complexes\cite{klepser2014_anchoring} have been reported.\\
From the theoretical perspective, numerous studies have investigated water adsorption on \ce{WO3}.\cite{albanese2017_h2o,foucaud2023_hydration,hurtado2020_periodic,ping2015_solvation,teusch2019_understanding,zhang2018_first}
Yet to the best of our knowledge, only two theoretical studies have addressed anchor groups on \ce{WO3}: one investigated benzoic acid, catechol, and phenylphosphonic acid on clean and defective \ce{WO3} surfaces\cite{jannet2022_first}, and another examined catechol on hydrated \ce{WO3} surfaces\cite{knodt2026_determining}.

In this study, we analyze the binding of benzoic acid (BA), benzenesulfonic acid (BSA), benzohydroxamic acid (BHA), phenylphosphonic acid (PPA), and phenylsilanetriol (PST) on a hydrated \ce{WO3} surface to identify anchoring groups that are promising for the further development of photoelectrochemical or photocatalytic water splitting.         

\section{Method}\label{section_method}

\begin{figure*}[h!]
 \centering
 \includegraphics{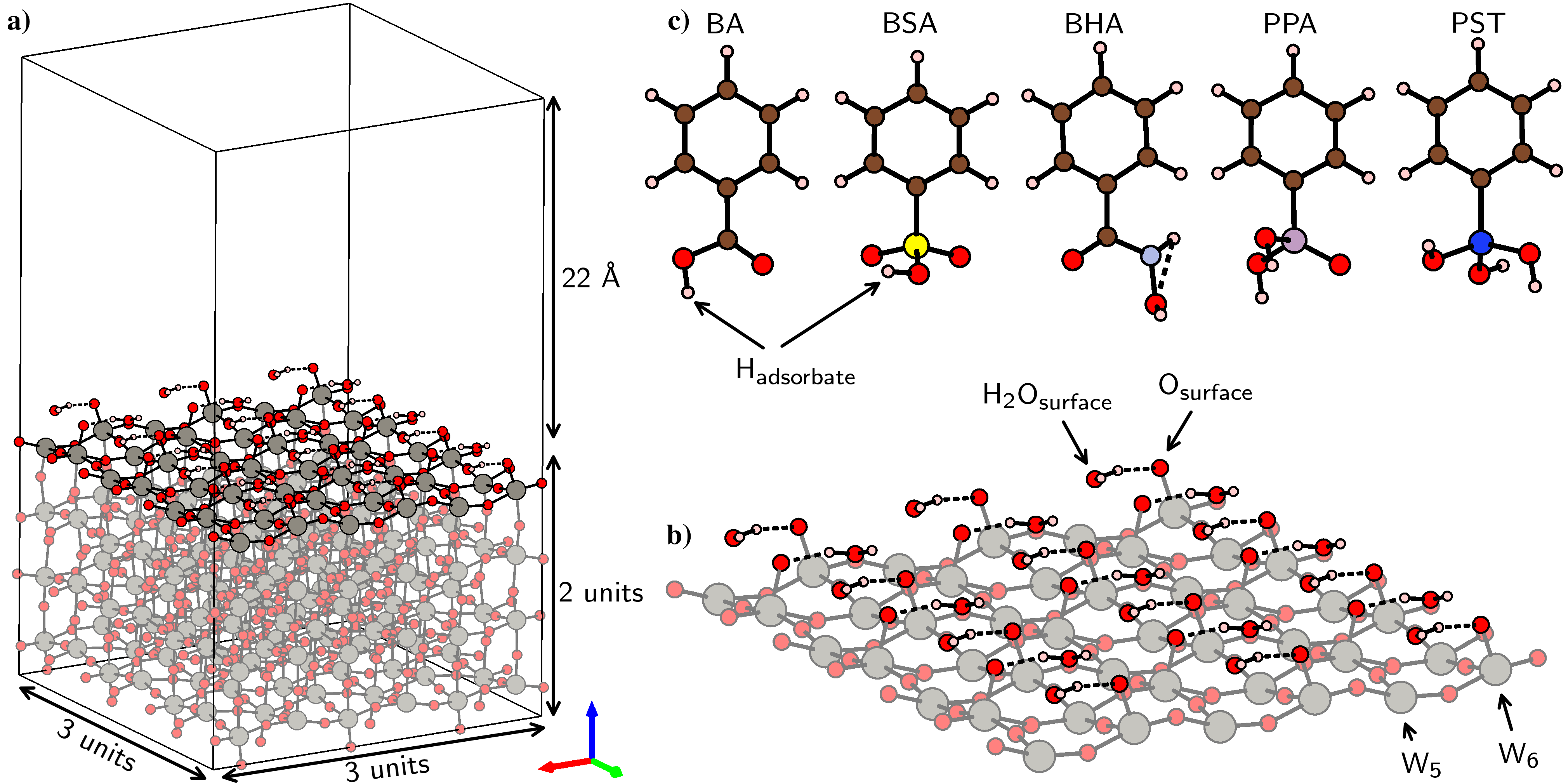}
 \caption{Ball-and-stick representations of the hydrated \ce{WO3} (3x3x2) slab model a), of a zoomed-in view of the surface layer b), and of the different anchor groups c). The red arrow of the coordinate system denotes the (100), green the (010), and blue the (001) direction. Atom colors: Tungsten (grey), oxygen (red), hydrogen (light pink), carbon (brown), sulfur (yellow), nitrogen (light blue), phosphorus (purple), silicon (dark blue). Abbreviations: Benzoic acid (BA), benzenesulfonic acid (BSA), benzohydroxamic acid (BHA), phenylphosphonic acid (PPA), phenylsilanetriol (PST).}
 \label{fig_methods}
\end{figure*}

Determining the energy with which a molecule anchors to a surface typically requires extensive optimization of nuclear coordinates, as there can be numerous geometries that the combined system of molecule and surface can assume, and the energetically lowest one has to be identified. Explicitly taking into account a surrounding solvent -- in our case water --  significantly further increases the number of possible nuclear configurations, and thus the computational effort. In the following, we outline our strategy for coping with this problem. 

Our calculations are based on Kohn-Sham density functional theory using the PBE\cite{perdew1996_generalized} functional and the Grimme D3\cite{grimme2010_a} dispersion correction as realized in the code \textit{VASP}\cite{kresse1994_ab,kresse1996_efficiency,kresse1996_efficient,kresse1999_from}.
We represent the \ce{WO3} surface by a slab based on the monoclinic unit cell\cite{ccdc_wo3} in the (001) lattice direction with the $(\sqrt{2} \times \sqrt{2})R45^\circ$ surface reconstruction.
We here use a supercell consisting of (3 x 3 x 2) bulk unit cells with about 22 \AA \ vacuum space in normal surface direction, see Figure \ref{fig_methods} a). This slab results in a similar surface structure as the (2 x 2 x 3) slab used in earlier work\cite{knodt2026_determining} (cf.\ Supporting Information (SI) Fig. S1).
Additionally, this extended surface model has the advantage that it can also be used to study the anchoring of a larger adsorbates.
During the geometry optimization, the atomic positions in the upper
unit cells (i.e., upper two W-layers and corresponding oxygen atoms) are allowed to relax, while the atoms in the lower unit cells (i.e., lower two W-layers and corresponding oxygen atoms) are kept fixed at the bulk coordinates.

Since \ce{WO3} is hydrophilic\cite{albanese2017_h2o,foucaud2023_hydration,hurtado2020_periodic,ping2015_solvation,teusch2019_understanding,zhang2018_first}, we explicitly include the first layer of water molecules at the surface in our calculations. (Further water molecules can implictly be taken into account via an implicit solvation model, see below.)
Figure \ref{fig_methods} a) shows the final optimized hydrated \ce{WO3} surface model.
The surface (cf. Figure \ref{fig_methods} b) consists of hydrogen bond networks with an alternating pattern between surface oxygen atoms (\ce{O}$_\text{surface}$) above six-coordiated surface tungsten atoms (\ce{W}$_\text{6}$) and surface water molecules (\ce{H2O}$_\text{surface}$) above five-coordiated surface tungsten atoms (\ce{W}$_\text{5}$).

\begin{figure*}[htbp]
 \centering
 \includegraphics[width=0.8\textwidth]{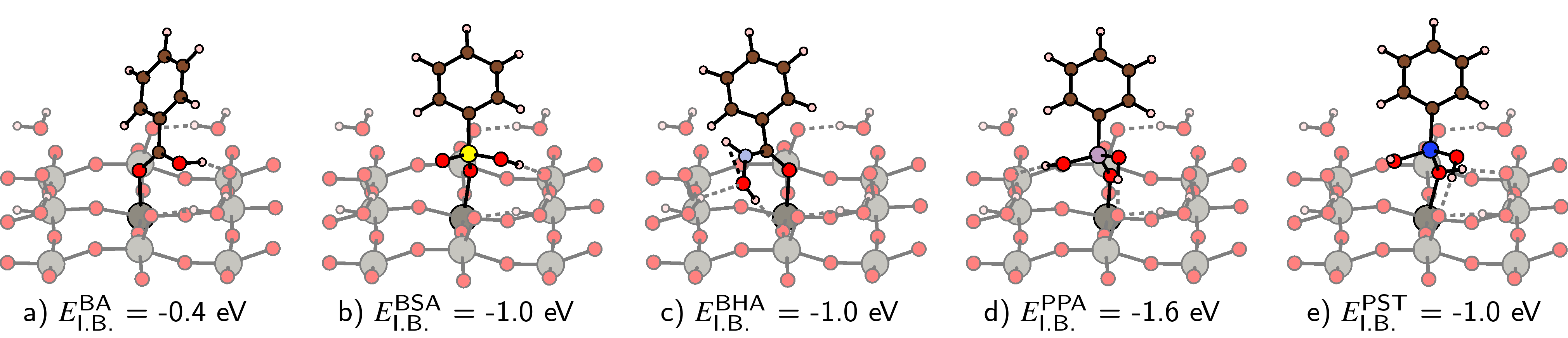}
 \caption{Side view of the binding scenarios that follow mechanism I. The energy $E_\text{I.B.}^\text{M}$ refers to the "I"mproved "B"alance energy of anchor group "M".}
 \label{fig_mechanism_1}
\end{figure*}

The initial atomic structures of all anchor groups originate from the Chemistry Database of the National Institutes of Health\cite{pubchem_ba,pubchem_bsa,pubchem_bha,pubchem_ppa,pubchem_pst,pubchem_water} and were optimized in a (20 \AA \ x 20 \AA \ x 20 \AA) cubic unit cell. (Throughout this paper, we use the terms "anchor group," "ligand," and "adsorbate" interchangeably.)
The molecular structures are shown in Figure \ref{fig_methods} c).
Besides dispersive, hydrogen bonded, and coordinative adsorption, these anchor groups can bind via their oxygen atoms that carrier an hydrogen atom (the latter is called \ce{H}$_\text{adsorbate}$ in later discussions).
For covalent adsorption to the \ce{WO3} surface, these O–H bonds in the anchor group must break, releasing hydrogen atoms.
Furthermore, the hydrated \ce{WO3} has to split off atoms, as each surface tungsten atom is occupied by either a surface oxygen atom \ce{O}$_\text{surface}$ or surface water molecule \ce{H2O}$_\text{surface}$. 
In this study we look at the situation that during the adsorption of the anchor group on the \ce{WO3} surface, the released hydrogen and oxygen atoms form $N$ water ``byproduct'' molecules (cf. condensation reaction\cite{pujari2014_covalent}).
This makes the usual approach of calculating the binding energy very complex: For each binding scenario, the ground state energy will depend on the position of the byproduct water molecule(s). 
This is an unpleasant situation, as there are typically numerous geometries in which a byproduct water molecule can attach to the rest of the system, e.g., somewhere to the hydrated surface.
Therefore, in the traditional approach of calculating binding energies, one is forced to spend a lot of computational effort on optimizing the geometry, exploring the byproducts' many possible configurations, although the detailed information about the byproduct geometry is typically of limited interest.

The computational effort can be significantly reduced when one is predominantly interested in the byproducts' contribution to the total energy, and not in its exact geometry and position.
For this type of situation Ref.\cite{knodt2026_determining} introduced the concept of the "improved balance energy",
\begin{eqnarray}
E_\text{Improved Balance} &= E_\text{M' on hyd. \ce{WO3} without N$\cdot$\ce{H2O}} - E_\text{M} - E_\text{hyd. \ce{WO3}} \notag \\
&+ N \cdot E_\text{\ce{H2O}} + N \cdot E_\text{Binding of \ce{H2O} on hyd. \ce{WO3}}
\label{eq_balance_energy_formula}
\end{eqnarray}
 and showed that it provides a good approximation to the binding energy.
 Here, $E_\text{M' on hyd. \ce{WO3} without N$\cdot$\ce{H2O}}$ is the ground state energy obtained by geometry optimization of the molecule M' adsorbed to the hydrated \ce{WO3} surface, where M' is the smaller molecule that emerges from the original, larger molecule M when the $N$ byproduct water molecules have split off.
Eq.\ (\ref{eq_balance_energy_formula}) accounts for the binding energy of the byproduct water molecules on the hydrated \ce{WO3} surface via $E_\text{Binding of \ce{H2O} on hyd. \ce{WO3}} = E_\text{\ce{H2O} on hyd. \ce{WO3}} - E_\text{\ce{H2O}} - E_\text{hyd. \ce{WO3}}$. 
Here, the energy $E_\text{\ce{H2O} on hyd. \ce{WO3}}$ refers to the ground state energy of the byproduct water molecule on the hydrated \ce{WO3} surface, 
$E_\text{hyd. \ce{WO3}}$ to the pure optimized hydrated \ce{WO3} surface, $E_\text{M}$ to the molecule, and $E_\text{\ce{H2O}}$ to a water molecule.
For determining the energies of the systems that involve molecules (M' or H$_2$O) in combination with the hydrated surface, we always optimized all coordinates of the system except for the bottom two layers of atoms of the WO$_3$ slab (as explained above in the context of Figure \ref{fig_methods}). 
In summary, Eq.\ (\ref{eq_balance_energy_formula}) neglects the interaction between the adsorbed molecule M' and the byproduct H$_2$O molecule(s), but takes into account the other contributions to the binding energy. 

\begin{figure*}[h!]
 \centering
 \includegraphics{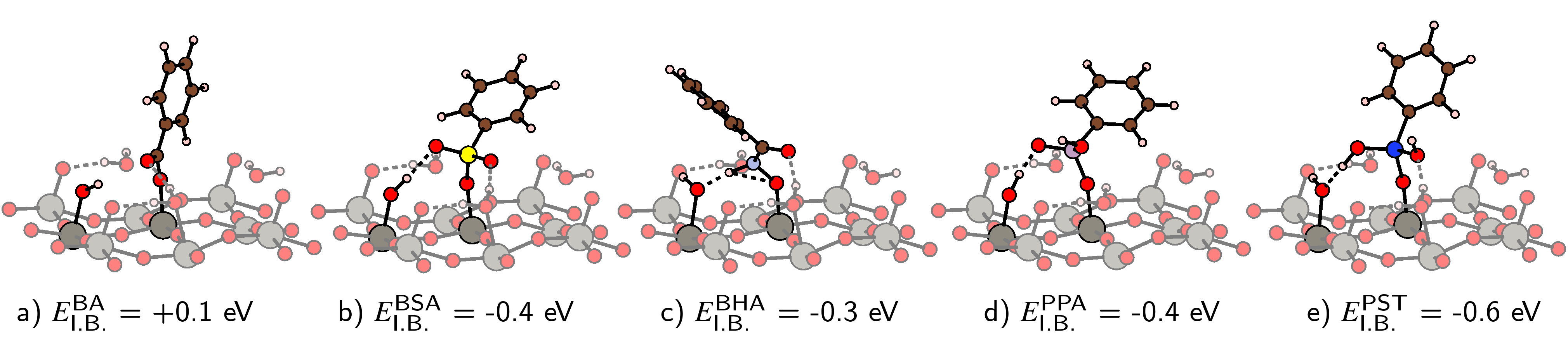}
 \caption{
Side view of the binding scenarios that follow mechanism II
 }
 \label{fig_mechanism_2}
\end{figure*}

The major advantage of this approach is that the interaction of the byproduct water molecule(s) with the surface has to be calculated only once, and not anew for every binding geometry of M'.
For our slab model this interaction is $E_\text{Binding of \ce{H2O} on hyd. \ce{WO3}}$ = -0.7 eV, and -0.3 eV with implicit solvation.
For all anchoring groups, we computed the improved balance energies both without and with the implicit solvation model \textit{VASPsol}\cite{mathew2014_implicit,mathew2019_implicit}.

\section{Results and Discussion}\label{section_results_and_discussion}

Here we are interested in anchoring scenarios that are energetically favorable (i.e. exhibit negative improved balance energies) and are expected to lead to a relevant level of electronic coupling between ligand and substrate. 
As it has been shown that anchoring based on dispersive interactions or hydrogen bonds supports only much weaker charge transfer between the anchoring group and the semiconductor than covalent binding \cite{knodt2026_determining,gareis2026submitted}, we restrict the following analysis to covalent binding mechanisms. 
However, covalent binding can only be achieved if there is one (for monodentate) or two (for bidentate) under-coordinated tungsten atoms at the surface. Consequently, one can identify four distinct covalent binding mechanisms.

\subsection{Mechanism I}\label{subsection_mechanism_I}

A first type of binding can be realized by removing a surface water molecule \ce{H2O}$_\text{surface}$ and transferring the hydrogen atom \ce{H}$_\text{adsorbate}$ from the anchor group to a neighboring surface oxygen atom \ce{O}$_\text{surface}$. 
The anchor group can then approach the tungsten atom \ce{W}$_\text{5}$ from above. 
To ensure consistency, all anchor groups were initialized with a similar orientation.
The lowest energy structures that we obtained by geometry optimization along these lines are shown in Figure \ref{fig_mechanism_1}.

For BA and BHA, we find that the adsorbate pulls the hydrogen atom \ce{H}$_\text{adsorbate}$ back from the neighboring surface oxygen atom \ce{O}$_\text{surface}$. 
This behavior is not observed for BSA, PPA, and PST. 
However, when one manually shifts the hydrogen atom closer to the anchor group and then performs a geometry optimization, the hydrogen atom prefers the oxygen atom of the anchor group. 
Furthermore, we find that binding of the oxo-group oxygen to \ce{W}$_\text{5}$ is energetically more favorable than binding of the hydroxy-group oxygen. 
Therefore, the intact anchor group above the tungsten atom \ce{W}$_\text{5}$ is in all cases the energetically favorable binding situation.

This kind of binding is also observed with water\cite{albanese2017_h2o,foucaud2023_hydration,hurtado2020_periodic,ping2015_solvation,teusch2019_understanding,zhang2018_first} and catechol\cite{knodt2026_determining}.
The five-coordinated tungsten atom \ce{W}$_\text{5}$ acts as a Lewis-acid site and, therefore, favors binding an oxygen atom.\cite{ping2015_solvation,albanese2017_h2o,hurtado2020_discovering}
Thus, this binding mechanism can be classified as coordinative covalent (and not as dispersive, contrary to the nomenclature used in our previous work\cite{knodt2026_determining}).
In view of our aim to focus on anchoring scenarios that promise to support charge-transfer between the ligand and the semiconductor after an electronic excitation, 
we take note of the fact
that the \ce{WO} bond distances in mechanism I are longer than that in the "classical" covalent bonds observed in mechanisms II-IV (see SI Section S3 for details).
Consequently, we expect a reduced electronic coupling for mechanism I.

\subsection{Mechanism II}\label{subsection_mechanism_II}

The next mechanism that we study focuses on the tungsten atoms \ce{W}$_\text{6}$ that are occupied by a surface oxygen atom \ce{O}$_\text{surface}$. 
To initiate binding to these atoms one can remove a surface oxygen atom \ce{O}$_\text{surface}$ and a hydrogen atom \ce{H}$_\text{adsorbate}$ from the anchor group, and a hydrogen of a neighboring surface water molecule \ce{H2O}$_\text{surface}$, leaving behind a surface hydroxyl group \ce{OH}$_\text{surface}$. 
For checking this mechanism, we optimized three different initial orientations for each of the different anchor groups. The lowest-energy structure obtained for each one is shown in Figure \ref{fig_mechanism_2}.

In contrast to mechanism I, all anchor groups stayed in a "classical" covalent binding mode (monodentate).
Using BSA as an example, we also tested the scenario in which the hydrogen atom of the surface hydroxyl \ce{OH}$_\text{surface}$ is transferred back to the anchor group, leaving a surface oxygen atom \ce{O}$_\text{surface}$.
However, during the geometry optimization, the surface oxygen \ce{O}$_\text{surface}$ pulled the hydrogen atom back.
Thus, the monodentate binding mode is energetically preferred.
Except for BA, we find negative balance energies for all anchor groups.
However, in relation to, e.g., the effects of (implicit) solvation discussed in Ref.\ \cite{knodt2026_determining} and section \ref{subsection_effects_of_implicit_solvation} below, the binding is not particularly strong.
One possible reason for the relatively weak binding has been proposed by Ben Jannet\cite{jannet2022_first} et al.: The formation of surface hydroxyl groups induces deformation, thereby increasing the total energy of the system.

\subsection{Mechanism III}\label{subsection_mechanism_III}

\begin{figure}[H]
 \centering
 \includegraphics{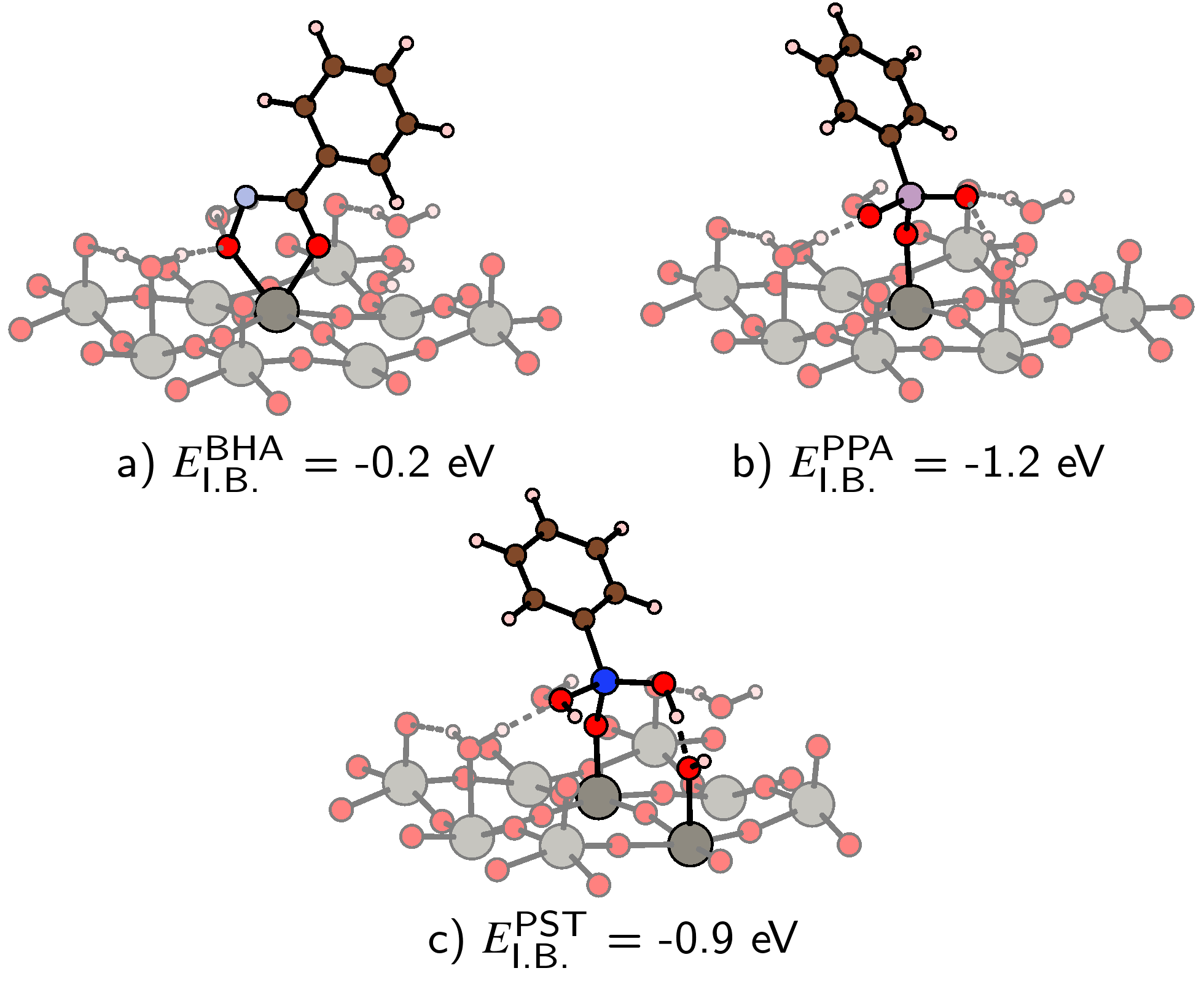}
 \caption{Visualization of the lowest energy configurations found for BHA, PPA, and PST following mechanism III for the binding to the hydrated \ce{WO3} surface.}
 \label{fig_mechanism_3}
\end{figure}

The anchor groups BHA, PPA, and PST carry two hydrogen atoms, cf.\ Figure \ref{fig_methods} c), and therefore, for these three a third binding mechanism can be conceived in which two hydrogen atoms from the anchor group and a surface oxygen atom \ce{O}$_\text{surface}$ form a byproduct H$_2$O.
 In the case of BHA, the second hydrogen atom originates from the nitrogen site.
For each anchor group, we optimized three monodentate and two bidentate chelating binding configurations. The lowest-energy structure that we found for each of these three anchor groups is shown in Figure \ref{fig_mechanism_3}.
For the BHA anchoring group, mechanism III leads to similar improved balance energies as mechanism II, 
and within mechanism III, the bidentate chelating configuration is as stable as the monodentate binding.

For PST and especially PPA, the monodentate binding within mechanism III yields significantly lower improved balance energies than mechanism II. 
In both cases, the bidentate chelating configuration is less favorable (see SI Section S3.3 for details).

As an aside we note a difference between PPA and PST: PPA does not pull a hydrogen atom from a neighboring surface water molecule \ce{H2O}$_\text{surface}$, whereas PST does. 
We checked that this difference is real by manually relocating a hydrogen atom closer to the PPA adsorbate, but after a geometry optimization, the hydrogen was pulled back to the surface water molecule \ce{H2O}$_\text{surface}$.

\subsection{Mechanism IV}\label{subsection_mechanism_IV}

\begin{figure}[H]
 \centering
 \includegraphics{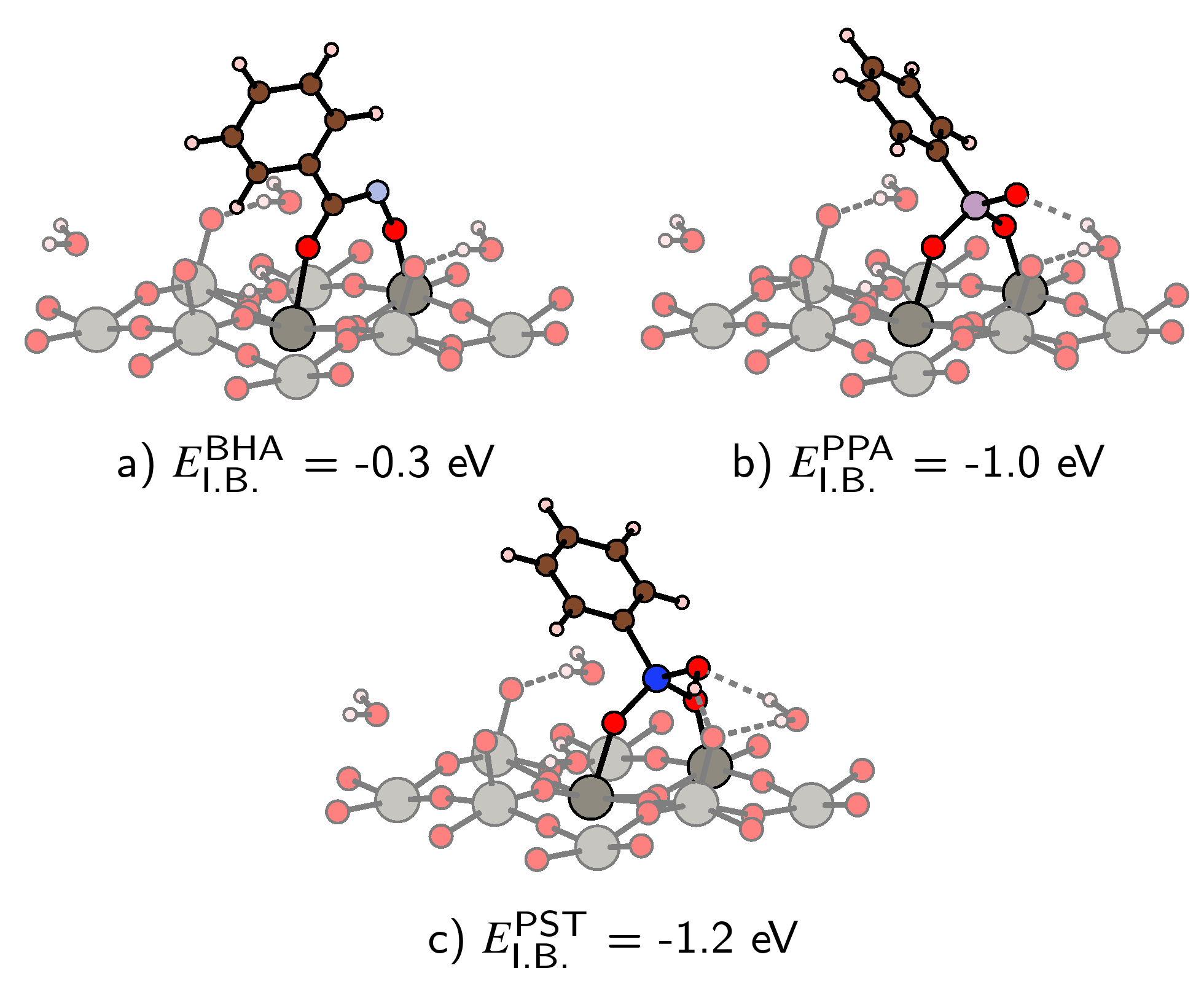}
 \caption{Visualization of the binding of BHA, PPA, and PST to the hydrated \ce{WO3} surface based on mechanism IV.}
 \label{fig_mechanism_4}
\end{figure}

Mechanism IV can be viewed as a combination of mechanisms I and III: Removal of a surface water molecule \ce{H2O}$_\text{surface}$, a surface oxygen atom \ce{O}$_\text{surface}$, and two hydrogen atoms \ce{H}$_\text{adsorbate}$ from the anchor groups is equivalent to the removal of two water molecules - and this enables a bridging bidentate binding configuration.
We studied this mechanism for BHA, PPA, and PST, optimizing two different initial geometries in each case. 
The lowest-energy structures are pictured in Figure \ref{fig_mechanism_4}.

We find similar improved balance energies for BHA and PPA as with mechanism III.
For the sake of completeness we mention that for PPA we also tested moving a hydrogen atom from a neighboring surface water molecule \ce{H2O}$_\text{surface}$ to the adsorbate. 
In a subsequent geometry optimization PPA kept the hydrogen atom and settled in an energetically less favorable binding configuration ($E_\text{Improved Balance}$ = -0.7 eV).
For PST, the improved balance energy increases compared to mechanism III, reaching -1.2 eV.
Additionally, we tested transferring the remaining hydrogen atom \ce{H}$_\text{adsorbate}$ of PST to a neighboring surface oxygen atom \ce{O}$_\text{surface}$.
However, during the subsequent geometry optimization, this hydrogen atom was pulled back to the PST adsorbate, and the geometry shown in Figure \ref{fig_mechanism_4} c) emerged as the energetically most favorable one.

\subsection{Effects of implicit solvation}\label{subsection_effects_of_implicit_solvation}

\begin{figure}[H]
 \centering
 \includegraphics{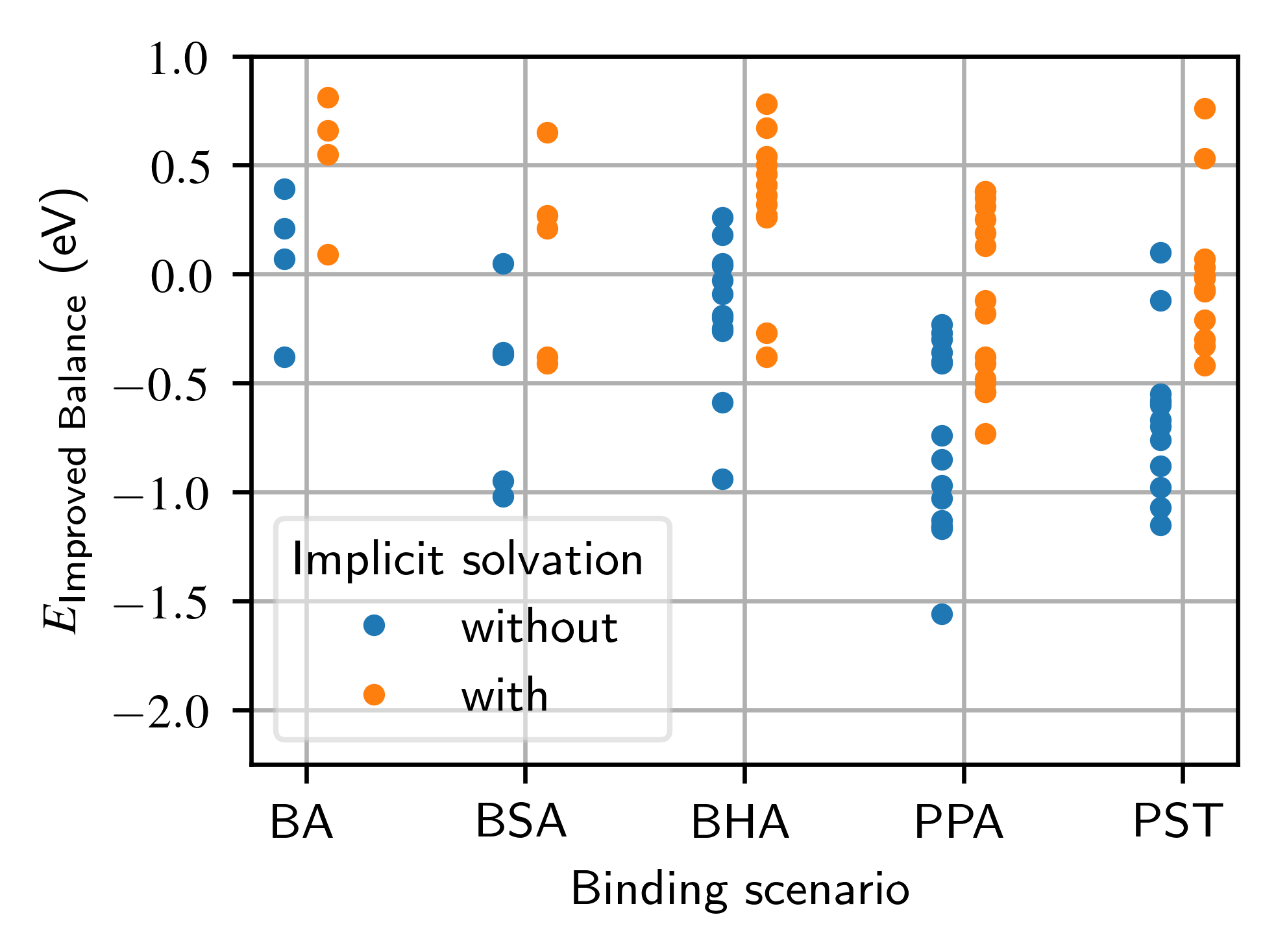}
 \caption{For each anchoring group (horizontal axis) the orange symbols mark the improved balance energies (vertical axis) that we found with implicit solvation. I.e., each dot corresponds to one geometry of the given anchoring group. Blue symbols denote the corresponding energies without implicit solvation.}
 \label{fig_effects_of_implicit_solvation}
\end{figure}

So far, we have analyzed the adsorption on a hydrated \ce{WO3} surface.
However, water molecules beyond the interfacial layer can also affect the binding energies. 
One can approximately take this into account with an implicit solvation model, and we did this as described in Ref. \cite{knodt2026_determining}.
Figure \ref{fig_effects_of_implicit_solvation} summarizes all of our findings. It shows for each anchoring group all of the improved balance energies (i.e., for all mechanisms I-IV and all geometries), and in each case with and without taking into account the implicit solvation model.

Several observations can be made.
First, one sees that the solvation model induces a nearly constant shift in the improved balance energies for each adsorbate (see SI Section S3.5 for details).
This is in line with observations made in earlier studies for other systems\cite{jannet2022_first,knodt2026_determining}.
Second, one sees that BA does not appear as a suitable anchoring group, as all energies with the solvation model (and the effects of the explicit first hydration layer that is included in both the orange and the blue symbols) are in the non-negative range. This shows that the binding of BA to \ce{WO3} faces strong competition from surrounding water molecules.
Also in the case of BSA and BHA, the majority of the improved balance energies are shifted towards positive values. 
The exceptions are the configurations from mechanism I, which retain negative improved balance energies even with solvation. 
However, as discussed in section \ref{subsection_mechanism_I}, these geometries are probably of lower interest as for them one expects a weaker electronic coupling due to the larger interatomic separation between ligand atoms and surface atoms.
Monodentate or bidentate binding modes promise higher electronic coupling, and these are realized by PPA and PST.
For these two anchor groups, many configurations yield negative improved balance energies even under implicit solvation.

\section{Conclusion}\label{section_conclusion}

This study presents an investigation of the adsorption of BA, BSA, BHA, PPA, and PST on \ce{WO3} surfaces. It is motivated by the aim of identifying ligands that can serve as anchoring groups for molecular complexes that can enhance the activity in photocatalytical or photoelectrochemical water splitting. Our study thus complements experimental work, such as those in Refs.\ \cite{klepser2014_anchoring,hofmann2026_anchoring}, on the theoretical side. 
A particular focus of our work has been on taking into account the effects of an aqueous environment. The first layer of water molecules on the WO$_3$ surface was explicitly taken into account, and the effects of further water were included via an implicit solvation model. 

Different binding mechanisms were realized for each anchoring group, and different starting geometries were energetically optimized in each case. While this procedure does not guarantee to find the absolutely lowest possible energy, it gives insight into typical energies, and is a reasonable approach for systems of the given size and complexity: For these, extensive ab-initio molecular dynamics simulated annealing runs would not only be computationally very challenging, but might also require unrealistic time scales due to kinetic hindrances. The fact that the overall set of geometry optimizations that we conducted lead to a consistent picture of the relative anchoring strengths is a reassuring sign.
We found that BA does not appear as a stable anchor group on hydrated \ce{WO3} surfaces due to the strong energetic competition from the surrounding water.
For BHA and BSA we could identify binding scenarios with negative improved balance energies in solvation. However, these involve coordinative covalent binding. Whether such binding will allow for an efficient charge transfer between the ligand and WO$_3$ is questionable.
The positive finding is that both the PPA and PST anchoring groups show negative balance energies for monodentate and bridging bidentate binding also in the aqueous environment. For this type of binding, there is hope for charge transfer, e.g., after an electronic excitation.\cite{knodt2026_determining,gareis2026submitted} PPA and PST thus appear as promising candidates for a stable and ``electronically active'' anchoring on hydrated \ce{WO3}.

\section*{Author contributions}
MK ran all the calculations, structured the data, and prepared
all figures. MK and SK
together conceptualized the theoretical work and analyzed the
data. MK wrote the first draft of the paper, which SK then worked over.
MK and SK together wrote the final manuscript.
SK acquired the funding.

\section*{Conflicts of interest}
There are no conflicts to declare.

\section*{Data availability}
The supplementary information (SI) provides the detailed
data and additional information for each section.
Numerical data that support the findings of this study are available in
the NOMAD\cite{scheidgen2023_nomad} dataset at \url{https://nomad-oasis.uni-bayreuth.de/prod/gui/user/uploads/upload/id/FhZQNlt2S0ycmkpi9JFPIQ}.
The structure of the NOMAD dataset is explained in the SI.

\section*{Acknowledgements}
We acknowledge fruitful discussions with Gerald Hörner, Birgit Weber, and Roland Marschall, and financial support by the Collaborative Research Center 1585 of the German Research Foundation (DFG) (SFB MultiTrans, Grant 492723217, project B02). Calculations were performed using the computational resources of the Erlangen National High Performance Computing Center (NHR@FAU) under project ELTRANS (b163cb) and NHR@FAU DFG Grant 440719683, and the festus-cluster and emil-cluster
of the Bayreuth Centre for High Performance Computing, DFG Grant 523317330 and 422127126). 



\balance


\bibliographystyle{rsc} 
\providecommand*{\mcitethebibliography}{\thebibliography}
\csname @ifundefined\endcsname{endmcitethebibliography}
{\let\endmcitethebibliography\endthebibliography}{}

\end{document}